\RequirePackage{fix-cm}\documentclass[aps,prl,preprint,groupedaddress,longbibliography]{revtex4-2}
\usepackage{amsmath,amssymb}
\usepackage{graphicx}\usepackage{xcolor}\usepackage[percent]{overpic}\definecolor{bornpanel}{RGB}{251,227,214}
\usepackage{needspace,placeins}
\usepackage[colorlinks=true,allcolors=blue]{hyperref}
\usepackage{soul}

\begin{document}
\title{A programmable acoustic analogue of stochastic measurement}

\author{Wai Chun Wong}
\affiliation{Centre for Metamaterial Research and Innovation, Department of Physics and Astronomy, 
University of Exeter, United Kingdom} 
\author{Jensen Li}
\email{Corresponding author. email: J.Li13@exeter.ac.uk}
\affiliation{Centre for Metamaterial Research and Innovation, Department of Physics and Astronomy, 
University of Exeter, United Kingdom}

\begin{abstract}
Classical waves can emulate coherent quantum dynamics, yet a dynamical analogue of measurement must also connect stochastic state selection with outcome statistics. Here we realize a programmable acoustic analogue in a pair of coupled cavities with state-dependent feedback and noise. A deterministic gain scan reveals competition between coherent coupling and gain contrast, producing dynamics consistent with an exceptional-point transition between oscillatory exchange and persistent cavity imbalance. Under tailored stochastic feedback, most recorded trajectories reach either the in-phase or out-of-phase mode threshold, and the outcome frequencies vary with the prepared mode populations, providing an experimental test of synthesized Born-rule statistics. Together, the measured trajectories and their preparation-dependent outcomes provide a time-resolved acoustic test of a dynamical model for Born-rule statistics. The programmability of the feedback also offers a route towards probabilistic operations in wave-based computation.
\end{abstract}\begingroup
\let\newpage\relax
\maketitle
\endgroup
\clearpage

Wave-based computing exploits the propagation and interference of signals encoded in wave amplitudes and phases. Metamaterials and metasurfaces provide platforms for such processing, with optical, electromagnetic and acoustic designs for computing and signal processing~\cite{Silva2014,Estakhri2019,Sol2022computing,Tzarouchis2025,Zuo2018,Zuo2018ode,ZangenehNejad2018computing,Lv2020,Momeni2023,Cotrufo2024}. Furthermore, time modulation extends these possibilities, with proposals for temporal operations and parallel acoustic and elastic-wave computation~\cite{Rizza2022,Castaldi2023,Mousa2024,Mousa2025}. The shared mathematical description of coherent wave amplitudes and quantum states has also motivated classical-wave analogues of quantum operations, including programmable optical transformations and nonseparable acoustic and elastic states~\cite{Tanuwijaya2024,Hasan2019,Hasan2021}. Quantum computation also involves measurement, which selects an outcome and updates the state accordingly~\cite{Briegel2009measurement,Uotila2025measurements}. This naturally raises the question of whether a classical-wave system can also emulate measurement-induced state selection with an analogous probability law.

For an ideal quantum measurement, Born's rule assigns outcome probabilities from the initial populations of the measurement eigenstates~\cite{Born1926}. Classical-wave experiments have reproduced some aspects of measurement statistics and conditional dynamics through deterministic wave propagation, including controlled outcoupling, with output intensities representing probabilities~\cite{Frustaglia2016,Nitsche2018}. Deterministic nonlinear dynamical models have also been proposed to drive state reduction and obtain Born-rule outcome statistics from ensembles of unresolved initial conditions or hidden variables~\cite{Pearle1976reduction,Geszti2018collapse}, while other theoretical approaches use time-dependent random fields and threshold detection to generate discrete events with approximately Born-rule statistics~\cite{Khrennikov2014hitting}. Beyond the final outcome statistics, continuous-measurement and stochastic-reduction models describe trajectories towards an outcome~\cite{GRW1986,PatelKumar2017,Tilloy2019}. In suitable models, fluctuations drive state selection without invoking hidden variables, while instantaneous populations predict the eventual outcomes conditioned on the measurement record~\cite{vanHandel2005reduction,BauerBernard2011,PatelKumar2017,Tilloy2019,WisemanMilburn2010}. Such stochastic trajectories have enabled experiments on monitoring, conditional reversal and measurement-based feedback~\cite{Murch2013,Pokorny2020,Katz2008reversal,Vijay2012feedback}, motivating classical-wave analogues that capture both stochastic evolution and final outcome statistics.

One route to stochastic state selection combines nonlinear, state-dependent gain and loss with time-dependent fluctuations, whose balance governs the outcome statistics. Programmable active acoustic metamaterials offer a platform for such dynamics: feedback enables reconfigurable and non-Hermitian wave control~\cite{Popa2015,Allam2017,Rivet2018,Koutserimpas2019,Cho2020,Wen2022}, while time-dependent modulation and active nonlinear designs enable a wide range of wave transformations, including non-reciprocal effects~\cite{Chen2021space,Cho2021,Wen2024,Wen2021,Liu2026kgap,Chen2019elastic,Chong2024,Popa2014,Guo2020,Guo2023}. Random temporal modulation can generate band-limited acoustic noise~\cite{Zhang2021random}. In a direct precursor, cross-cavity-coupled nonlinear gain and loss can steer coupled acoustic resonators towards the non-Hermitian eigenmode with the highest gain in the ideal model~\cite{Wong2026}. Adding noise to the feedback lets us test on the same platform whether each mode’s selection probability can equal its initial population.

\begin{figure}[!htbp]
  \centering
  \includegraphics[width=12cm]{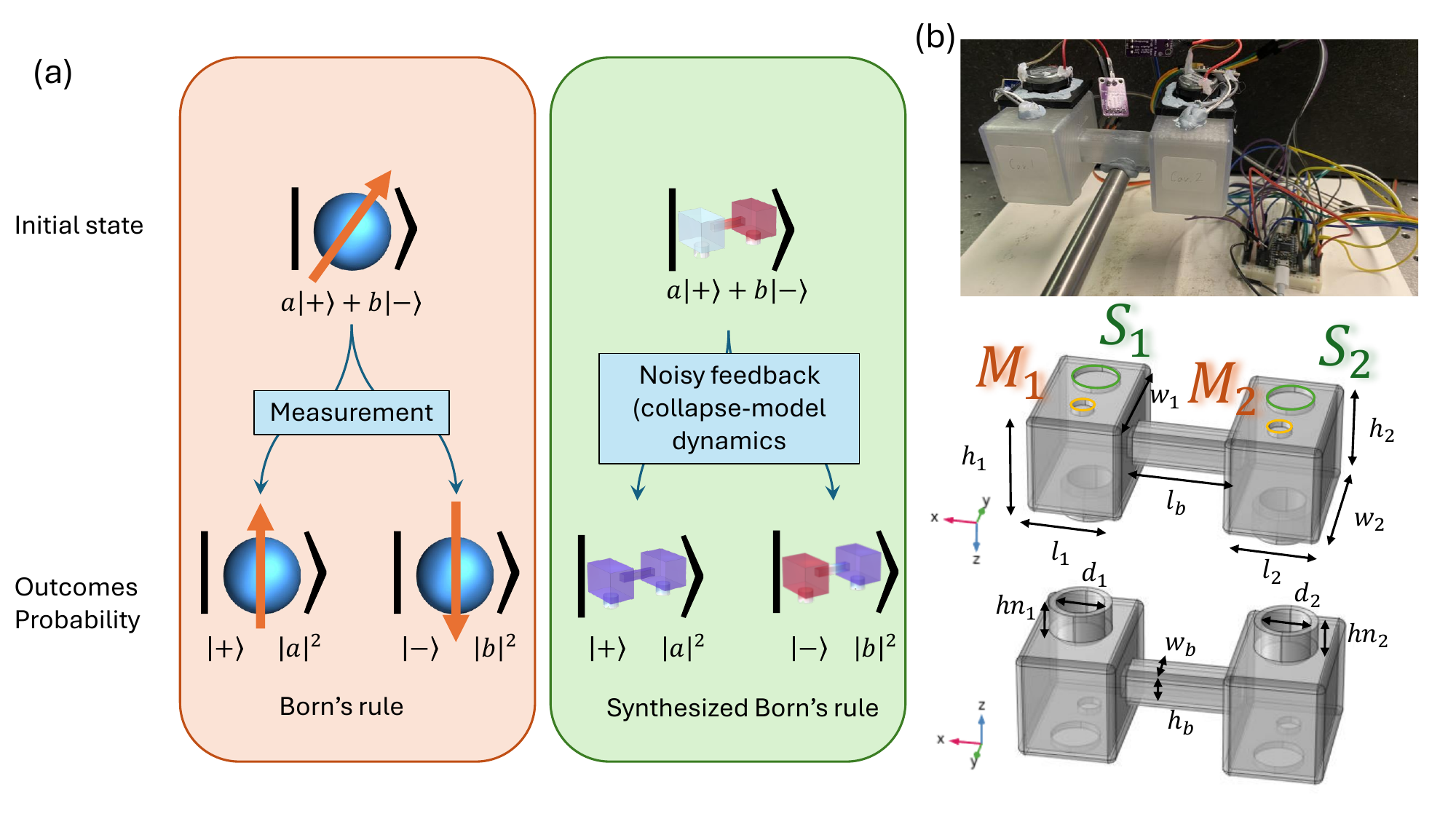}
  \caption{Acoustic synthesis of a Born-rule selection protocol. (a) For a normalized state $a|+\rangle+b|-\rangle$, quantum measurement (left) and ideal acoustic selection (right) give probabilities $|a|^2$ and $|b|^2$ for $|+\rangle$ and $|-\rangle$, respectively. The acoustic outcomes are the in-phase and out-of-phase cavity modes. (b) Coupled Helmholtz resonators. Below the photograph, the top view (upper drawing) locates the pressure microphones $M_1,M_2$ and the speakers $S_1,S_2$ for gain and noise. The bottom view (lower drawing) shows the resonator necks. The bridge couples the cavities. Dimensions are given in Appendix~\ref{app:acoustic_born}.}
  \label{fig:concept}
\end{figure}

Here we realize a classical-wave analogue of stochastic measurement in two coupled acoustic cavities. State-dependent gain and noise drive the field toward one of two acoustic modes. We track individual trajectories to test whether the mean mode population stays fixed during selection, and compare the outcome frequencies with the Born probabilities set by the prepared state. Programmable mode selection offers a route to measurement-based control and probabilistic operations with classical waves.

\FloatBarrier
\Needspace{8\baselineskip}
In Fig.~\ref{fig:concept}(a), measuring the normalized spin state $a|+\rangle+b|-\rangle$ in the $|\pm\rangle$ basis gives the outcomes $|+\rangle$ and $|-\rangle$ with Born probabilities $|a|^2$ and $|b|^2$, respectively (left)~\cite{Born1926}. We seek the same law for selection of the in-phase and out-of-phase acoustic modes (right), using the two Helmholtz resonators joined by a bridge in Fig.~\ref{fig:concept}(b). Let $\mathbf p=(p_1,p_2)^T$ be the cavity pressures and $\mathbf q=(q_1,q_2)^T$ the net volume outflows through the necks and bridge. For cavity compliance $C$, volume balance and air inertia give
\begin{equation}
 C\dot{\mathbf p}=-\mathbf q,\qquad
 \dot{\mathbf q}=CH^2\mathbf p.
 \label{eq:passive_pressure_flow}
\end{equation}
Here $H=\bar\omega I-\kappa\sigma_x$, where $\bar\omega$ is the mean mode frequency and $2\kappa$ is the splitting produced by the bridge (Appendix~\ref{app:acoustic_born}). The matrix $I$ is the identity, and $\sigma_x$, $\sigma_y$, and $\sigma_z$ are the Pauli matrices in cavity coordinates. Scaling the outflows as $\boldsymbol\chi=-H^{-1}\mathbf q/C$ gives $\dot{\mathbf p}=H\boldsymbol\chi$ and $\dot{\boldsymbol\chi}=-H\mathbf p$. In a mode of frequency $\omega$, $\chi=\dot p/\omega$, so a cosine pressure is paired with a negative-sine quadrature. The two real fields form the complex acoustic state $\Psi=\mathbf p+i\boldsymbol\chi$. Its passive dynamics take Schr\"odinger form, $i\dot\Psi=H\Psi$, with $H$ the acoustic Hamiltonian in angular-frequency units. In the cavity basis $|1\rangle,|2\rangle$ of $\Psi$, the in-phase and out-of-phase eigenmodes $|\pm\rangle=(|1\rangle\pm|2\rangle)/\sqrt{2}$ satisfy $H|\pm\rangle=\omega_\pm|\pm\rangle$.

Microphones $M_1,M_2$ record the cavity pressures, from which the controller estimates $\Psi$ for feedback. Speakers $S_1,S_2$ supply the preparation drive and apply the feedback through the pressure balance, so the feedback acts on $d\mathbf p$, the real part of $d\Psi$. To recover the prepared mode populations as outcome frequencies, we require zero drift, so the populations stay fixed on average as individual trajectories fluctuate. For a Hermitian observable $O$, define $\langle O\rangle=\Psi^\dagger O\Psi/(\Psi^\dagger\Psi)$ and $B=O-\langle O\rangle I$. Standard diffusive quantum measurement uses $B$ acting on the full complex state. We choose acoustic noise along the pressure gradient of $\langle O\rangle$, proportional to $\operatorname{Re}(B\Psi)$, and cancel its It\^o drift with a deterministic pressure correction $2\nu^2\mathbf g$. This gives the stochastic acoustic wave equation in It\^o form
\begin{align}
 d\mathbf p&=(H\boldsymbol\chi+2\nu^2\mathbf g)\,dt
       +2\nu\operatorname{Re}(B\Psi)\,dW,\nonumber\\
 d\boldsymbol\chi&=-H\mathbf p\,dt,
 \label{eq:acoustic_real}
\end{align}
where $W$ is a standard Wiener process shared by the two channels and $\nu$ sets the noise strength. Appendix~\ref{app:acoustic_born} derives the correction
\[
 \mathbf g=4\frac{\|\operatorname{Re}(B\Psi)\|^2}{\Psi^\dagger\Psi}\,\mathbf p
          -(\operatorname{Re}B)\operatorname{Re}(B\Psi).
\]
Combining the two pressure-feedback terms into a real increment $d\mathbf U$ gives the complex form
\begin{equation}
 d\Psi=-iH\Psi\,dt+d\mathbf U,\qquad d\mathbf U=2\nu^2\mathbf g\,dt+2\nu\operatorname{Re}(B\Psi)\,dW.
 \label{eq:acoustic_state}
\end{equation}
It\^o's formula then gives
\begin{equation}
 d\langle O\rangle=\frac{i\Psi^\dagger[H,O]\Psi}{\Psi^\dagger\Psi}\,dt
      +4\nu\frac{\|\operatorname{Re}(B\Psi)\|^2}{\Psi^\dagger\Psi}\,dW.
 \label{eq:acoustic_observable}
\end{equation}
The drift vanishes when $[H,O]=0$.

For selection of the in-phase and out-of-phase modes, we take $O=\sigma_x$. Since $\sigma_x$ commutes with $H$, Eq.~\eqref{eq:acoustic_observable} makes $x=\langle\sigma_x\rangle$ a bounded martingale. The normalized state $\Psi/\sqrt{\Psi^\dagger\Psi}=a|+\rangle+b|-\rangle$ has mode populations $|a|^2=(1+x)/2$ and $|b|^2=(1-x)/2$. For $\nu>0$, Appendix~\ref{app:acoustic_born} shows that $x(t)$ converges almost surely to $+1$ or $-1$, so each population approaches the indicator of its selection. At either endpoint $B\Psi=0$ and the selected mode oscillates passively. By the martingale property, the current population equals the conditional mean of its endpoint indicator, giving the selection probabilities
\begin{equation}
 \Pr(\pm\mid\mathcal F_t)=\frac{1\pm x(t)}{2},
 \label{eq:acoustic_conditional_born}
\end{equation}
where $\mathcal F_t$ is the preparation and feedback history through $t$. At $t=0$ these reduce to the Born probabilities of the prepared state in Fig.~\ref{fig:concept}(a). The experiment assigns outcomes using finite-time thresholds.

\begin{figure}[!t]
  \centering
  \includegraphics[width=9cm]{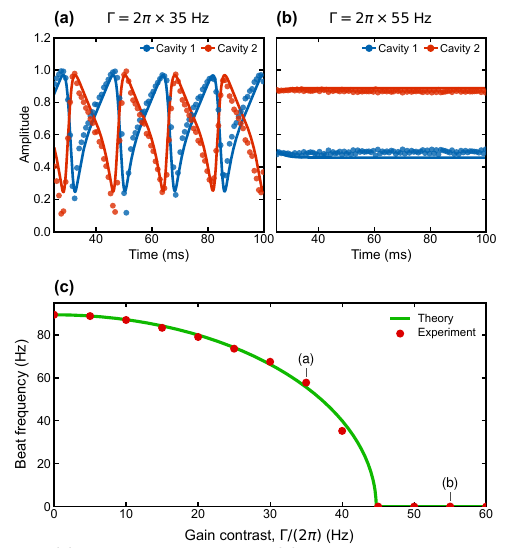}
  \caption{Deterministic gain scan. (a,b) The normalized envelopes show amplitude exchange at 35~Hz and persistent cavity 2 dominance at 55~Hz. Blue and orange denote cavities 1 and 2. Points are measurements and lines show the model with fitted initial states. (c) The beat frequency falls across the gain scan, with labels (a) and (b) marking the two example settings. Red points show measured beats, with estimates below 5~Hz plotted at zero. The green curve shows the nominal model.}
  \label{fig:det}
\end{figure}

Before testing stochastic mode selection, we use the deterministic gain scan in Fig.~\ref{fig:det} to estimate the bridge coupling $\kappa$ and see how the programmed gain translates into acoustic gain through the controller, microphones, and speakers. With noise off, we choose $O=\sigma_z$ to apply gain and loss to opposite cavities. Since $[H,\sigma_z]\ne0$, the gain contrast competes with exchange through the bridge, producing a transition from oscillatory exchange to persistent cavity imbalance as we increase the contrast. We excite the pair with a nominal 671~Hz speaker drive and record the cavity pressures. Fixed linear feedback from each microphone to its own speaker helps offset intrinsic losses ($\gamma_1/(2\pi)=31.1$~Hz for cavity 1 and $\gamma_2/(2\pi)=28.9$~Hz for cavity 2), with I/Q weights setting the feedback gain and phase. At zero programmed gain contrast, the summed and differenced microphone signals peak near 633 and 722~Hz, respectively, identifying the in-phase and out-of-phase resonances. Their mean gives $\bar\omega/(2\pi)\simeq677$~Hz, close to the drive frequency. The zero-gain beat frequency of 89.45~Hz gives $\kappa/(2\pi)\simeq45$~Hz. For each setting, we compare the responses over the interval from 25 to 100~ms, during which the programmed contrast is held fixed.
With $z=\langle\sigma_z\rangle$, the pressure direction in Eq.~\eqref{eq:acoustic_state} is $\operatorname{Re}(B\Psi)=(\sigma_z-zI)\mathbf p$. Driving this direction with a deterministic coefficient $-2\Gamma$, where $\Gamma$ is the effective angular gain rate, gives
\[
 \dot\Psi=-iH\Psi-2\Gamma(\sigma_z-zI)\mathbf p.
\]
To compare with the measured envelopes, write $\Psi(t)=\mathbf c(t)e^{-i\bar\omega t}$, so $z=\mathbf c^\dagger\sigma_z\mathbf c/E$ with $E=\mathbf c^\dagger\mathbf c$. If $\mathbf c$ and $z$ vary little over a carrier period, averaging $\mathbf p=\operatorname{Re}\Psi$ in the rotating frame gives the envelope equation
\begin{equation}
 \dot{\mathbf c}=i\kappa\sigma_x\mathbf c-\Gamma(\sigma_z-zI)\mathbf c.
 \label{eq:det}
\end{equation}
The common nonlinear term $\Gamma z\mathbf c$ balances the net gain or loss, conserving $E$~\cite{Wong2026}. It rescales both cavity amplitudes equally, so $i\kappa\sigma_x-\Gamma\sigma_z$ governs their relative evolution. Substituting $e^{-i(\omega-\bar\omega)t}$ gives $(\omega-\bar\omega)^2=\kappa^2-\Gamma^2$, with the frequencies and eigenvectors coalescing at the exceptional point $|\Gamma|=\kappa$. Below the transition, the real splitting $2\sqrt{\kappa^2-\Gamma^2}$ gives a nominal beat period of about 18~ms at the 35~Hz setting, consistent with the measured exchange [Fig.~\ref{fig:det}(a)]. Above it, a populated higher-gain mode dominates, with its growth balanced in steady state by the nonlinear term. At the nominal 55~Hz setting, the higher-gain eigenmode has a cavity-amplitude ratio $|c_2/c_1|\simeq1.9$. The measured ratio is slightly lower, with cavity 2 remaining dominant [Fig.~\ref{fig:det}(b)]. The reference curve in Fig.~\ref{fig:det}(c) uses the programmed settings as nominal gain rates and places the exceptional point near the 45~Hz programmed setting. The measured beat first falls below the 5~Hz cutoff at that setting. With $\kappa$ fixed, the resolved beats below the transition can be used to estimate the effective acoustic gain.

\begin{figure}[htbp]
  \centering
  \includegraphics[width=12.6cm]{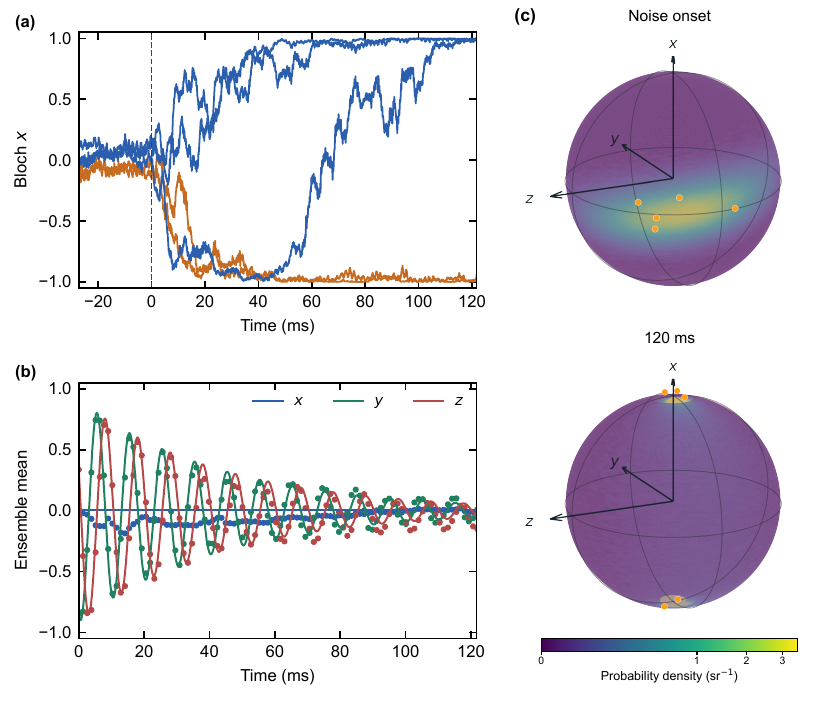}
  \caption{Stochastic evolution for the nearly balanced preparation. (a) Five measured trajectories of $x$. Blue and orange denote positive and negative final imbalance, respectively, and the dashed line marks noise onset. (b) Measured means $\overline{x}$, $\overline{y}$, and $\overline{z}$ (points) and the fit from Eq.~\eqref{eq:ensemble_coordinates} (lines). (c) Bloch spheres at noise onset and 120~ms later. Orange points show the five measured trajectories from (a), and surface color shows the simulated probability density per solid angle.}
  \label{fig:stochastic}
\end{figure}

\FloatBarrier
\Needspace{8\baselineskip}
We first test stochastic selection from a nearly balanced preparation. A 5~ms pulse at 675~Hz drives cavity 1 alone, exciting the in-phase and out-of-phase modes equally in the ideal pair. The onset of the state-dependent gain and noise modeled by $d\mathbf U$ in Eq.~\eqref{eq:acoustic_state} defines $t=0$ in Fig.~\ref{fig:stochastic}. Under the same preparation and feedback settings, the five measured trajectories in panel (a) start near $x=0$ and follow different fluctuating paths toward the in-phase mode ($x=+1$) or the out-of-phase mode ($x=-1$). For the measured points in panel (b), the overbar denotes a measurement average over 30 trajectories at each time. As the trajectories separate, the mean population difference $\overline{x}$ stays near its initial value, consistent with the zero drift in Eq.~\eqref{eq:acoustic_observable} for $[\sigma_x,H]=0$. The oscillations of $\overline{y}$ and $\overline{z}$, with $y=\langle\sigma_y\rangle$, track the beat between the modes, and their diminishing amplitude shows the decay of ensemble coherence between the modes. We fit the measured means with the scalar model derived in Appendix~\ref{app:implementation}, which gives
\begin{equation}
 \begin{aligned}
  \frac{d\overline{x}}{dt}&=0,\\
  \frac{d\overline{y}}{dt}&=2\kappa\overline{z}-2\nu^2\overline{y},\\
  \frac{d\overline{z}}{dt}&=-2\kappa\overline{y}-2\nu^2\overline{z},
 \end{aligned}
 \label{eq:ensemble_coordinates}
\end{equation}
where the same overbar denotes the model ensemble average over noise realizations at each time. The transverse means rotate at angular frequency $2\kappa$ and decay at rate $2\nu^2$. We first fit the decay of the measured $|\overline{y}+i\overline{z}|$ in Fig.~\ref{fig:stochastic}(b), obtaining $\nu^2=11.5$~s$^{-1}$ and a transverse decay time $1/(2\nu^2)\simeq43$~ms. Holding this decay rate fixed, we then fit the complex transverse mean $\overline{y}+i\overline{z}$ over the same window and obtain $\kappa/(2\pi)$ which agrees with the value in Fig.~\ref{fig:det}. During the stochastic experiment, we again use linear feedback to compensate for intrinsic cavity loss. The microcontroller estimates $\Psi$ in real time with I/Q filters, which pair a pressure signal (I) with an estimate of its quadrature (Q) near the two resonances, avoiding the buildup of microphone offsets in a running integral. Using this estimate, the controller forms deterministic feedback from $\mathbf g$ and obtains stochastic feedback by scaling $\operatorname{Re}(B\Psi)$ by a Gaussian noise sample with a normal distribution. The same sample is used for both speaker channels and held for eight updates (about $86~\mu\mathrm{s}$) to limit excitation of higher-frequency modes omitted from $H$. For the plotted trajectories, we use the recorded microphone signal with I/Q filters to reconstruct $\Psi$.

The two snapshots in Fig.~\ref{fig:stochastic}(c) show the five trajectories from panel (a) on the Bloch sphere. At noise onset, the measured Bloch vectors $(x,y,z)$ (black points) cluster near the equator. After 120~ms, they gather near both poles. The vertical coordinate $x$ measures the mode-population difference, with the in-phase mode at the upper pole and the out-of-phase mode at the lower pole. The colored surfaces show the simulated state distributions at the same times. We estimate the starting distribution from the measured onset angles and evolve samples from it using the sequentially fitted $\nu^2$ and $\kappa$ from panel (b).

\begin{figure}[htbp]
  \centering
  \includegraphics[width=7.5cm]{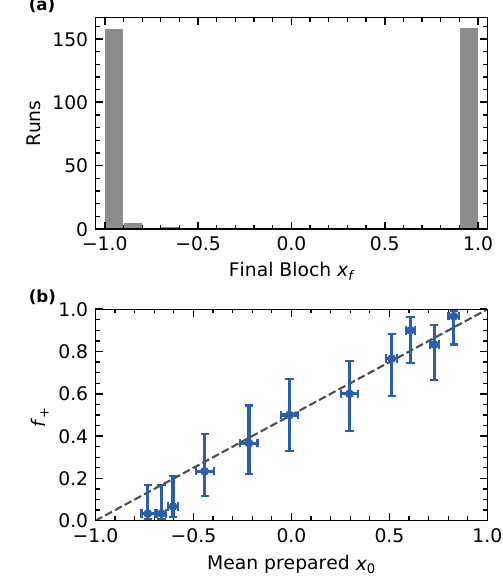}
  \caption{Mode selection across eleven preparations. (a) Histogram of the final imbalance $x_f$ for 330 trajectories. (b) In-phase fraction $f_+$ ($x_f\geq0.9$) versus mean prepared imbalance. The dashed line shows the Born-rule prediction. Vertical and horizontal bars show 95\% Wilson and bootstrap intervals, respectively.}
  \label{fig:outcomes}
\end{figure}

Finally, we test the Born rule by varying the cavity drive ratio $1:r$ around the nearly balanced $r=0$ case in Fig.~\ref{fig:stochastic}. Negative $r$ gives opposite-phase drives, and the ideal initial imbalance is $x_0=2r/(1+r^2)$. We record 30 trajectories per setting ($r=-0.5,-0.4,\ldots,+0.5$). The final imbalance $x_f$ is the median of $x(t)$ over approximately 300--360~ms after noise onset (about seven to eight fitted transverse decay times). Here, we restrict the scan to $|r|\leq0.5$, for which the ideal in-phase fraction $f_+=(1+x_0)/2$ spans $0.1$--$0.9$. This range allows us to probe stochastic selection over a broad range of initial populations while avoiding the vicinity of the mode poles, where the diminishing stochastic feedback makes the dynamics particularly sensitive to experimental imperfections. The distribution peaks near $x_f=\pm1$ [Fig.~\ref{fig:outcomes}(a)]. The thresholds $x_f\geq0.9$ and $x_f\leq-0.9$ classify 159 positive and 158 negative outcomes, leaving 13 undecided. The classified trajectories retain their sign throughout the window. Earlier and later final windows preserve the trend in outcome fractions. Panel (b) compares the measured in-phase fraction with this Born-rule prediction (dashed line). The fraction is taken over all 30 trajectories per setting, and $x_0$ is the mean of their pre-onset medians of $x(t)$. Across all biased settings, the measured in-phase fractions $f_+$ follow the trend predicted by selection probabilities in Eq.~(\ref{eq:acoustic_conditional_born}), $P(+)=(1+x_0)/2$, the acoustic analogue of Born's rule.

In conclusion, our work shows programmable acoustic feedback can produce stochastic selection between two coupled-cavity modes. Individual trajectories approach either mode, while the mean imbalance of remains approximately constant, as predicted by the ideal zero-drift model.  Across eleven preparations of initial state, the outcome fractions vary with the initial mode populations in the manner that reflects Born's rule. The platform thus provides a time-resolved test of measurement-like wave dynamics and stochastic selection. This programmable classical-wave platform enables the study of analogues of quantum phenomena and offers a route towards probabilistic operations in wave-based computation and measurement-based control. Extending calibrated feedback to larger resonator networks would allow us to test whether a selected eigenmode can drive a subsequent wave operation.

\section*{Data and code availability}

The data and analysis code supporting this study are available from the authors upon reasonable request.

\bibliography{references}

@article{Born1926,
  author = {Born, Max},
  title = {Zur Quantenmechanik der Sto{\ss}vorg{\"a}nge},
  journal = {Zeitschrift f{\"u}r Physik},
  volume = {37},
  number = {12},
  pages = {863--867},
  year = {1926},
  doi = {10.1007/BF01397477}
}

@article{GRW1986,
  author = {Ghirardi, G. C. and Rimini, A. and Weber, T.},
  title = {Unified Dynamics for Microscopic and Macroscopic Systems},
  journal = {Physical Review D},
  volume = {34},
  pages = {470--491},
  year = {1986},
  doi = {10.1103/PhysRevD.34.470}
}

@article{PatelKumar2017,
  author = {Patel, Apoorva and Kumar, Parveen},
  title = {Weak Measurements, Quantum-State Collapse, and the Born Rule},
  journal = {Physical Review A},
  volume = {96},
  pages = {022108},
  year = {2017},
  doi = {10.1103/PhysRevA.96.022108}
}

@article{Pokorny2020,
  author = {Pokorny, Fabian and Zhang, Chi and Higgins, Gerard and Cabello, Ad{\'a}n and Kleinmann, Matthias and Hennrich, Markus},
  title = {Tracking the Dynamics of an Ideal Quantum Measurement},
  journal = {Physical Review Letters},
  volume = {124},
  pages = {080401},
  year = {2020},
  doi = {10.1103/PhysRevLett.124.080401}
}

@article{Frustaglia2016,
  author = {Frustaglia, Diego and Baltan{\'a}s, Jos{\'e} P. and Vel{\'a}zquez-Ahumada, Mar{\'i}a C. and Fern{\'a}ndez-Prieto, Armando and Lujambio, Aintzane and Losada, Vicente and Freire, Manuel J. and Cabello, Ad{\'a}n},
  title = {Classical Physics and the Bounds of Quantum Correlations},
  journal = {Physical Review Letters},
  volume = {116},
  pages = {250404},
  year = {2016},
  doi = {10.1103/PhysRevLett.116.250404}
}

@article{Wong2026,
  author = {Wong, Wai Chun and Chaplain, Gregory J. and Li, Jensen},
  title = {Eigenmode steering in spatiotemporal gain--loss acoustic metamaterials},
  journal = {Materials Horizons},
  year = {2026},
  volume = {13},
  pages = {4627--4633},
  doi = {10.1039/D5MH02136G},
  url = {https://pubs.rsc.org/en/content/articlehtml/2026/mh/d5mh02136g}
}

@misc{Tilloy2019,
  author = {Tilloy, Antoine},
  title = {Continuous collapse models on finite dimensional Hilbert spaces},
  year = {2019},
  eprint = {1910.03278},
  archivePrefix = {arXiv},
  primaryClass = {quant-ph},
  url = {https://arxiv.org/abs/1910.03278v1},
  note = {arXiv:1910.03278v1}
}

@article{Tanuwijaya2024,
  author = {Tanuwijaya, Randy Stefan and Liang, Hong and Xi, Jiawei and Wong, Wai Chun and Yung, Tsz Kit and Tam, Wing Yim and Li, Jensen},
  title = {Metasurface for programmable quantum algorithms with classical and quantum light},
  journal = {Nanophotonics}, volume = {13}, pages = {927--936}, year = {2024}, doi = {10.1515/nanoph-2023-0844}
}

@article{Hasan2021,
  author = {Hasan, M. Arif and Runge, Keith and Deymier, Pierre A.},
  title = {Experimental classical entanglement in a 16 acoustic qubit-analogue},
  journal = {Scientific Reports}, volume = {11}, pages = {24248}, year = {2021}, doi = {10.1038/s41598-021-03789-5}
}

@article{Nitsche2018,
 author = {Nitsche, Thomas and Barkhofen, Sonja and Kruse, Regina and Sansoni, Linda and Stefanak, Martin and Gabris, Aurel and Potocek, Vaclav and Kiss, Tamas and Jex, Igor and Silberhorn, Christine},
 title = {Probing measurement-induced effects in quantum walks via recurrence},
 journal = {Science Advances}, volume = {4}, pages = {eaar6444}, year = {2018}, doi = {10.1126/sciadv.aar6444}
}

@article{Murch2013,
 author = {Murch, K. W. and Weber, S. J. and Macklin, C. and Siddiqi, I.},
 title = {Observing single quantum trajectories of a superconducting quantum bit},
 journal = {Nature}, volume = {502}, pages = {211--214}, year = {2013}, doi = {10.1038/nature12539}
}

@article{Estakhri2019,
 author={Mohammadi Estakhri, Nasim and Edwards, Brian and Engheta, Nader},
 title={Inverse-designed metastructures that solve equations},
 journal={Science}, volume={363}, pages={1333--1338}, year={2019}, doi={10.1126/science.aaw2498}
}

@article{Rivet2018,
 author={Rivet, Etienne and Brandst{\"o}tter, Andre and Makris, Konstantinos G. and Rotter, Stefan and Lissek, Herv{\'e} and Fleury, Romain},
 title={Constant-pressure sound waves in non-Hermitian disordered media},
 journal={Nature Physics}, volume={14}, pages={942--947}, year={2018}, doi={10.1038/s41567-018-0188-7}
}

@article{Koutserimpas2019,
 author={Koutserimpas, Theodoros T. and Rivet, Etienne and Lissek, Herv{\'e} and Fleury, Romain},
 title={Active Acoustic Resonators with Reconfigurable Resonance Frequency, Absorption, and Bandwidth},
 journal={Physical Review Applied}, volume={12}, pages={054064}, year={2019}, doi={10.1103/PhysRevApplied.12.054064}
}

@article{Guo2020,
 author={Guo, Xinxin and Lissek, Herv{\'e} and Fleury, Romain},
 title={Improving Sound Absorption Through Nonlinear Active Electroacoustic Resonators},
 journal={Physical Review Applied}, volume={13}, pages={014018}, year={2020}, doi={10.1103/PhysRevApplied.13.014018}
}

@article{Zhang2021random,
 author={Zhang, Y. and Wu, K. and Wang, C. and Huang, L.},
 title={Towards altering sound frequency at will by a linear meta-layer with time-varying and quantized properties},
 journal={Communications Physics}, volume={4}, pages={220}, year={2021}, doi={10.1038/s42005-021-00721-1}
}

@article{Silva2014, author={Silva, Alexandre and Monticone, Francesco and Castaldi, Giuseppe and Galdi, Vincenzo and Al{\`u}, Andrea and Engheta, Nader}, title={Performing mathematical operations with metamaterials}, journal={Science}, volume={343}, pages={160--163}, year={2014}, doi={10.1126/science.1242818}}

@article{Lv2020, author={Lv, Zengyao and Liu, Peng and Pei, Yongmao}, title={Temporal acoustic wave computational metamaterials}, journal={Applied Physics Letters}, volume={117}, pages={131902}, year={2020}, doi={10.1063/5.0018758}}

@article{Momeni2023, author={Momeni, Ali and Rahmani, Babak and Mall{\'e}jac, Matthieu and Del Hougne, Philipp and Fleury, Romain}, title={Backpropagation-free training of deep physical neural networks}, journal={Science}, volume={382}, pages={1297--1303}, year={2023}, doi={10.1126/science.adi8474}}

@article{Popa2014, author={Popa, Bogdan-Ioan and Cummer, Steven A.}, title={Non-reciprocal and highly nonlinear active acoustic metamaterials}, journal={Nature Communications}, volume={5}, pages={3398}, year={2014}, doi={10.1038/ncomms4398}}

@article{Popa2015, author={Popa, Bogdan-Ioan and Shinde, Durvesh and Konneker, Adam and Cummer, Steven A.}, title={Active acoustic metamaterials reconfigurable in real time}, journal={Physical Review B}, volume={91}, pages={220303}, year={2015}, doi={10.1103/PhysRevB.91.220303}}

@article{Cho2020, author={Cho, Choonlae and Wen, Xinhua and Park, Namkyoo and Li, Jensen}, title={Digitally virtualized atoms for acoustic metamaterials}, journal={Nature Communications}, volume={11}, pages={251}, year={2020}, doi={10.1038/s41467-019-14124-y}}

@article{Wen2021, author={Wen, Xinhua and Zhu, Xinghong and Wu, Hong Wei and Li, Jensen}, title={Realizing spatiotemporal effective media for acoustic metamaterials}, journal={Physical Review B}, volume={104}, pages={L060304}, year={2021}, doi={10.1103/PhysRevB.104.L060304}}

@article{Wen2022, author={Wen, Xinhua and Zhu, Xinghong and Fan, Alvin and Tam, Wing Yim and Zhu, Jie and Wu, Hong Wei and Lemoult, Fabrice and Fink, Mathias and Li, Jensen}, title={Unidirectional amplification with acoustic non-Hermitian space--time varying metamaterial}, journal={Communications Physics}, volume={5}, pages={18}, year={2022}, doi={10.1038/s42005-021-00790-2}}

@article{Liu2026kgap, author={Liu, Ziling and Zhu, Xinghong and Zhang, Zhi-Guo and Zhang, Wei-Min and Chen, Xue and Yang, Yong-Qiang and Peng, Ruwen and Wang, Mu and Li, Jensen and Wu, Hong-Wei}, title={Temporal super-cell engineering and acoustic amplification in dispersive phononic time crystals}, journal={Nature Communications}, volume={17}, pages={7079}, year={2026}, doi={10.1038/s41467-026-73459-5}}

@article{Wen2024, author={Wen, Xinhua and Cho, Choonlae and Zhu, Xinghong and Park, Namkyoo and Li, Jensen}, title={Nonreciprocal field transformation with active acoustic metasurfaces}, journal={Science Advances}, volume={10}, pages={eadm9673}, year={2024}, doi={10.1126/sciadv.adm9673}}

@article{Hasan2019, author={Hasan, M. Arif and Calderin, L. and Lata, T. and Lucas, P. and Runge, K. and Deymier, P. A.}, title={The sound of {Bell} states}, journal={Communications Physics}, volume={2}, pages={106}, year={2019}, doi={10.1038/s42005-019-0203-z}}

@article{Guo2023, author={Guo, Xinxin and Lissek, Herv{\'e} and Fleury, Romain}, title={Observation of non-reciprocal harmonic conversion in real sounds}, journal={Communications Physics}, volume={6}, pages={93}, year={2023}, doi={10.1038/s42005-023-01217-w}}

@article{Zuo2018, author={Zuo, Shu-Yu and Tian, Ye and Wei, Qi and Cheng, Ying and Liu, Xiao-Jun}, title={Acoustic analog computing based on a reflective metasurface with decoupled modulation of phase and amplitude}, journal={Journal of Applied Physics}, volume={123}, pages={091704}, year={2018}}

@article{Cho2021, author={Cho, Choonlae and Wen, Xinhua and Park, Namkyoo and Li, Jensen}, title={Acoustic {Willis} meta-atom beyond the bounds of passivity and reciprocity}, journal={Communications Physics}, volume={4}, pages={82}, year={2021}, doi={10.1038/s42005-021-00584-6}}

@article{Mousa2024, author={Mousa, Mohamed and Nouh, Mostafa}, title={Parallel mechanical computing: Metamaterials that can multitask}, journal={Proceedings of the National Academy of Sciences}, volume={121}, pages={e2407431121}, year={2024}, doi={10.1073/pnas.2407431121}}

@article{Mousa2025, author={Mousa, M. and Moghaddaszadeh, M. and Nouh, M.}, title={Analog dual classifier via a time-modulated neuromorphic metasurface}, journal={Physical Review Applied}, volume={24}, pages={044059}, year={2025}, doi={10.1103/s22f-n7w8}}

@article{Rizza2022, author={Rizza, Carlo and Castaldi, Giuseppe and Galdi, Vincenzo}, title={Short-pulsed metamaterials}, journal={Physical Review Letters}, volume={128}, pages={257402}, year={2022}, doi={10.1103/PhysRevLett.128.257402}}

@article{Allam2017, author={Allam, Ahmed and Elsabbagh, Adel and Akl, Wael}, title={Experimental demonstration of one-dimensional active plate-type acoustic metamaterial with adaptive programmable density}, journal={Journal of Applied Physics}, volume={121}, pages={125106}, year={2017}, doi={10.1063/1.4979020}}

@article{Chen2021space, author={Chen, Zhaoxian and Peng, Yugui and Li, Haoxiang and Liu, Jingjing and Ding, Yujiang and Liang, Bin and Zhu, Xue-Feng and Lu, Yanqing and Cheng, Jianchun and Al{\`u}, Andrea}, title={Efficient nonreciprocal mode transitions in spatiotemporally modulated acoustic metamaterials}, journal={Science Advances}, volume={7}, pages={eabj1198}, year={2021}, doi={10.1126/sciadv.abj1198}}

@article{Chen2019elastic, author={Chen, Yangyang and Li, Xiaopeng and Nassar, Hussein and Norris, Andrew N. and Daraio, Chiara and Huang, Guoliang}, title={Nonreciprocal wave propagation in a continuum-based metamaterial with space-time modulated resonators}, journal={Physical Review Applied}, volume={11}, pages={064052}, year={2019}, doi={10.1103/PhysRevApplied.11.064052}}

@article{Chong2024, author={Chong, Christopher and Kim, Brian and Wallace, Evelyn and Daraio, Chiara}, title={Modulation instability and wavenumber bandgap breathers in a time layered phononic lattice}, journal={Physical Review Research}, volume={6}, pages={023045}, year={2024}, doi={10.1103/PhysRevResearch.6.023045}}

@article{Castaldi2023, author={Castaldi, Giuseppe and Rizza, Carlo and Engheta, Nader and Galdi, Vincenzo}, title={Multiple actions of time-resolved short-pulsed metamaterials}, journal={Applied Physics Letters}, volume={122}, pages={021701}, year={2023}, doi={10.1063/5.0132554}}

@article{Cotrufo2024, author={Cotrufo, Michele and Esfahani, Sedigheh and Korobkin, Dmitriy and Al{\`u}, Andrea}, title={Temporal signal processing with nonlocal optical metasurfaces}, journal={npj Nanophotonics}, volume={1}, pages={39}, year={2024}, doi={10.1038/s44310-024-00039-0}}

@article{Tzarouchis2025, author={Tzarouchis, Dimitrios C. and Edwards, Brian and Engheta, Nader}, title={Programmable wave-based analog computing machine: a metastructure that designs metastructures}, journal={Nature Communications}, volume={16}, pages={908}, year={2025}, doi={10.1038/s41467-025-56019-1}}

@article{ZangenehNejad2018computing,
  author = {Zangeneh-Nejad, Farzad and Fleury, Romain},
  title = {Performing mathematical operations using high-index acoustic metamaterials},
  journal = {New Journal of Physics},
  volume = {20},
  pages = {073001},
  year = {2018},
  doi = {10.1088/1367-2630/aacba1}
}

@article{Zuo2018ode,
  author = {Zuo, Shuyu and Wei, Qi and Tian, Ye and Cheng, Ying and Liu, Xiaojun},
  title = {Acoustic analog computing system based on labyrinthine metasurfaces},
  journal = {Scientific Reports},
  volume = {8},
  pages = {10103},
  year = {2018},
  doi = {10.1038/s41598-018-27741-2}
}

@article{Sol2022computing,
  author = {Sol, Jerome and Smith, David R. and del Hougne, Philipp},
  title = {Meta-programmable analog differentiator},
  journal = {Nature Communications},
  volume = {13},
  pages = {1713},
  year = {2022},
  doi = {10.1038/s41467-022-29354-w}
}

@article{Briegel2009measurement,
 author={Briegel, H. J. and Browne, D. E. and D{\"u}r, W. and Raussendorf, R. and Van den Nest, M.},
 title={Measurement-based quantum computation}, journal={Nature Physics}, volume={5}, pages={19--26}, year={2009}, doi={10.1038/nphys1157}
}

@inproceedings{Uotila2025measurements,
 author={Uotila, Valter and Salmenper{\"a}, Ilmo and Becker, Leo and Meijer-van de Griend, Arianne and Shinde, Aakash Ravindra and Nurminen, Jukka K.},
 title={Perspectives on Utilization of Measurements in Quantum Algorithms}, booktitle={2025 IEEE International Conference on Quantum Software}, pages={48--59}, year={2025}, doi={10.1109/QSW67625.2025.00016}
}

@book{WisemanMilburn2010,
 author={Wiseman, Howard M. and Milburn, Gerard J.},
 title={Quantum Measurement and Control}, publisher={Cambridge University Press}, year={2010}
}

@article{vanHandel2005reduction, author={van Handel, Ramon and Stockton, John K. and Mabuchi, Hideo}, title={Feedback control of quantum state reduction}, journal={IEEE Transactions on Automatic Control}, volume={50}, number={6}, pages={768--780}, year={2005}, doi={10.1109/TAC.2005.849193}}

@article{BauerBernard2011, author={Bauer, Michel and Bernard, Denis}, title={Convergence of repeated quantum nondemolition measurements and wave-function collapse}, journal={Physical Review A}, volume={84}, pages={044103}, year={2011}, doi={10.1103/PhysRevA.84.044103}}

@article{Khrennikov2014hitting,
 author={Khrennikov, Andrei},
 title={Born's formula from statistical mechanics of classical fields and theory of hitting times},
 journal={Physica A: Statistical Mechanics and its Applications},
 volume={393}, pages={207--221}, year={2014}, doi={10.1016/j.physa.2013.09.009}
}

@article{Katz2008reversal, author={Katz, Nadav and Neeley, Matthew and Ansmann, M. and Bialczak, Radoslaw C. and Hofheinz, M. and Lucero, Erik and O'Connell, A. and Wang, H. and Cleland, A. N. and Martinis, John M. and Korotkov, Alexander N.}, title={Reversal of the weak measurement of a quantum state in a superconducting phase qubit}, journal={Physical Review Letters}, volume={101}, pages={200401}, year={2008}, doi={10.1103/PhysRevLett.101.200401}}

@article{Vijay2012feedback, author={Vijay, R. and Macklin, C. and Slichter, D. H. and Weber, S. J. and Murch, K. W. and Naik, R. and Korotkov, A. N. and Siddiqi, I.}, title={Stabilizing Rabi oscillations in a superconducting qubit using quantum feedback}, journal={Nature}, volume={490}, pages={77--80}, year={2012}, doi={10.1038/nature11505}}

@article{Pearle1976reduction, author={Pearle, Philip}, title={Reduction of the state vector by a nonlinear {Schr\"o}dinger equation}, journal={Physical Review D}, volume={13}, pages={857--868}, year={1976}, doi={10.1103/PhysRevD.13.857}}

@article{Geszti2018collapse, author={Geszti, Tam\'as}, title={Nonlinear unitary quantum collapse model with self-generated noise}, journal={Journal of Physics A: Mathematical and Theoretical}, volume={51}, pages={175308}, year={2018}, doi={10.1088/1751-8121/aab800}}

\appendix

\setcounter{secnumdepth}{2}
\section{Deriving the stochastic acoustic wave equation for the coupled cavities}\label{app:acoustic_born}

Let $p_j$ be the pressure in cavity $j$ and $q_j$ its net volume outflow through the neck and bridge. Let $q_b$ be the bridge volume flow rate, positive from cavity 1 to cavity 2, so the neck outflows are $q_1-q_b$ and $q_2+q_b$. With cavity compliance $C$ and neck inertance $L$, volume balance and neck inertia give
\begin{equation}
 \begin{aligned}
 C\dot p_1&=-q_1, & C\dot p_2&=-q_2,\\
 L(\dot q_1-\dot q_b)&=p_1, & L(\dot q_2+\dot q_b)&=p_2.
 \end{aligned}
 \label{eq:appendix_pressure_flow}
\end{equation}
The bridge, with inertance $L_b$, obeys $L_b\dot q_b=p_1-p_2$.

For the sample in Fig.~\ref{fig:concept}(b), each cavity has dimensions $(h,w,l)=(4.0,5.6,3.5)$~cm, each circular neck has diameter $d=2.0$~cm and length $h_n=1.5$~cm, and the bridge has length $l_b=5.0$~cm and a square cross section with $w_b=h_b=1.05$~cm. Using the physical duct lengths, the ideal lumped coefficients are
\[
 C=\frac{hwl}{\rho_0 c_0^2},\qquad
 L=\frac{4\rho_0 h_n}{\pi d^2},\qquad
 L_b=\frac{\rho_0 l_b}{w_b h_b},
\]
where $\rho_0$ is the air density and $c_0$ is the sound speed. With $\rho_0=1.21$~kg/m$^3$ and $c_0=343$~m/s, the geometry gives $C\simeq5.51\times10^{-10}$~m$^3$/Pa, $L\simeq57.8$~Pa\,s$^2$/m$^3$, and $L_b\simeq549$~Pa\,s$^2$/m$^3$.

Substituting the bridge law into the second row of Eq.~\eqref{eq:appendix_pressure_flow} gives
\[
 \dot{\mathbf q}=\left[\frac{I}{L}+\frac{I-\sigma_x}{L_b}\right]\mathbf p=CH^2\mathbf p,
\]
where $H$ is the positive square root of the flow matrix in brackets divided by $C$. Since $I-\sigma_x$ has eigenvalues $0$ and $2$ on even mode $|+\rangle$ and odd mode $|-\rangle$, the squared mode frequencies are $\omega_+^2=1/(LC)$ and $\omega_-^2=1/(LC)+2/(CL_b)$. Thus $H|\pm\rangle=\omega_\pm|\pm\rangle$ and $H=\bar\omega I-\kappa\sigma_x$, with $\bar\omega=(\omega_++\omega_-)/2$ and $\kappa=(\omega_--\omega_+)/2$.

Scaling the outflows as $\boldsymbol\chi=-H^{-1}\mathbf q/C$ gives $\dot{\mathbf p}=H\boldsymbol\chi$ and $\dot{\boldsymbol\chi}=-H\mathbf p$. In a passive mode, a cosine pressure is paired with a negative-sine quadrature. Integrating the quadrature equation gives
\begin{equation}
 \boldsymbol\chi(t)=\boldsymbol\chi(0)-H\int_0^t\mathbf p(s)\,ds.
\end{equation}
For pressure-based reconstruction, $H$ can be approximated by $\bar\omega I$ when $\kappa\ll\bar\omega$.

The two real fields form the complex state $\Psi=\mathbf p+i\boldsymbol\chi$, which obeys $\dot\Psi=-iH\Psi$ during passive evolution. A real speaker increment $d\mathbf U$ adds to $d\mathbf p$, giving $d\Psi=-iH\Psi\,dt+d\mathbf U$. We model $d\mathbf U$ with a drift term proportional to $dt$ and a noise term proportional to $dW$, where $W$ is a standard Wiener process shared by both channels.

For a Hermitian observable $O$ with eigenvalues $o_{\min}<o_{\max}$, write $E=\Psi^\dagger\Psi$, $\langle O\rangle=\Psi^\dagger O\Psi/E$, and $B=O-\langle O\rangle I$. Applying It\^o's quotient rule, with the real increment $d\mathbf U$ acting at fixed $\boldsymbol\chi$, gives
\begin{equation}
 \begin{aligned}
 d\langle O\rangle={}&\frac{i\Psi^\dagger[H,O]\Psi}{E}\,dt
  +\frac{2\operatorname{Re}(B\Psi)^T d\mathbf U}{E}\\
 &+\frac{d\mathbf U^T(\operatorname{Re}B)d\mathbf U}{E}
  -\frac{4(\mathbf p^T d\mathbf U)(\operatorname{Re}(B\Psi)^T d\mathbf U)}{E^2}.
 \end{aligned}
\end{equation}
The term linear in $d\mathbf U$ identifies $\operatorname{Re}(B\Psi)$ as the pressure-gradient direction. Choose noise along it and write $d\mathbf U=2\nu^2\mathbf g\,dt+2\nu\operatorname{Re}(B\Psi)\,dW$. With $A=\|\operatorname{Re}(B\Psi)\|^2/E$, substituting this increment into the observable equation gives
\begin{equation}
 \begin{aligned}
 d\langle O\rangle={}&\frac{i\Psi^\dagger[H,O]\Psi}{E}\,dt+4\nu A\,dW\\
 &+\frac{4\nu^2}{E}\operatorname{Re}(B\Psi)^T
 \bigl[\mathbf g+(\operatorname{Re}B)\operatorname{Re}(B\Psi)-4A\mathbf p\bigr]\,dt.
 \end{aligned}
 \label{eq:acoustic_observable_substituted}
\end{equation}
For mode selection, we now take $[O,H]=0$, so the Hamiltonian contribution vanishes. Setting the bracket to zero cancels the feedback contribution and gives $\mathbf g=4A\mathbf p-(\operatorname{Re}B)\operatorname{Re}(B\Psi)$. This yields Eq.~\eqref{eq:acoustic_state} and the drift-free observable equation
\begin{equation}
 d\langle O\rangle=4\nu A\,dW.
\end{equation}
The two feedback coefficients are bounded by constants times $\sqrt{EA}$, and $A$ is bounded. It\^o's rule then gives bounded drift and diffusion coefficients for $\log E$, so $E$ stays positive and finite on finite intervals when $E(0)>0$.

For $\nu>0$, the bounded martingale $\langle O\rangle(t)$ converges almost surely. Its second moment satisfies
\begin{equation}
 \mathbb E[\langle O\rangle(t)^2]=\mathbb E[\langle O\rangle(0)^2]
 +16\nu^2\mathbb E\!\int_0^t A(s)^2\,ds .
\end{equation}
Since $\langle O\rangle$ stays in $[o_{\min},o_{\max}]$, this gives $\int_0^\infty A(s)^2\,ds<\infty$ almost surely. A pressure node can make $A$ vanish momentarily even when both modes are present. To account for the passive rotation, use the bounded scalar
\[
 Z=\operatorname{Im}\frac{(B\Psi)^T H^{-1}(B\Psi)}{E},
\]
where $T$ denotes ordinary transpose. In the passive dynamics, $B$ and $E$ are constant and $B\Psi$ rotates under $H$. Using $\|B\Psi\|^2/E=(\langle O\rangle-o_{\min})(o_{\max}-\langle O\rangle)$, differentiation gives
\[
 \left.\frac{dZ}{dt}\right|_{\rm passive}
 =-\frac{2\operatorname{Re}[(B\Psi)^T(B\Psi)]}{E}
 =2(\langle O\rangle-o_{\min})(o_{\max}-\langle O\rangle)-4A.
\]
The first two state derivatives of $Z$ scale as $E^{-1/2}$ and $E^{-1}$. Thus the feedback contributes a drift bounded by a constant times $\sqrt A+A$ and a diffusion bounded by a constant times $\sqrt A$. Their time-averaged contributions vanish almost surely, by H\"older's inequality for the drift and the linear bound on the stochastic integral's quadratic variation. Since $Z$ is bounded and the time average of $A$ tends to zero, time averaging its evolution gives $(\langle O\rangle(\infty)-o_{\min})(o_{\max}-\langle O\rangle(\infty))=0$. Thus each trajectory almost surely selects one of the two modes.

The upper-mode population $(\langle O\rangle(t)-o_{\min})/(o_{\max}-o_{\min})$ is a bounded martingale whose limit is the indicator of the upper outcome. Taking the conditional expectation of this limit gives
\begin{equation}
 \Pr(o_{\max}\mid\mathcal F_t)=\frac{\langle O\rangle(t)-o_{\min}}{o_{\max}-o_{\min}},\qquad
 \Pr(o_{\min}\mid\mathcal F_t)=\frac{o_{\max}-\langle O\rangle(t)}{o_{\max}-o_{\min}}.
\end{equation}
For $O=\sigma_x$ these become Eq.~\eqref{eq:acoustic_conditional_born}. At $t=0$, the probabilities equal the prepared mode populations, giving Born's rule.

\section{Deriving the effective ensemble equations}\label{app:implementation}

For the mode selection in Fig.~\ref{fig:stochastic}, take $B=\sigma_x-xI$. Since $[H,\sigma_x]=0$ and the pressure correction cancels the feedback drift, Eq.~\eqref{eq:acoustic_observable_substituted} gives $dx=4\nu A\,dW$ with $A=\|\operatorname{Re}(B\Psi)\|^2/E$.

The first approximation uses the carrier mean of $A$ to set the reduced diffusion amplitude. Holding the slow coordinates fixed, denote an average over the common carrier phase by $\langle\cdot\rangle_{\mathrm{car}}$. The two quadratures contribute equally to $\|B\Psi\|^2$ over the cycle, so
\[
 \langle A\rangle_{\mathrm{car}}=\frac{\|B\Psi\|^2}{2E}=\frac{1-x^2}{2},
\]
where the last equality uses $\sigma_x^2=I$. The carrier-averaged quadratic variation per unit time of the pressure law is $16\nu^2\langle A^2\rangle_{\mathrm{car}}$. To define the reduced diffusion, we replace $A$ by its carrier mean in the noise coefficient of $dx=4\nu A\,dW$. This gives $dx=4\nu\langle A\rangle_{\mathrm{car}}\,dW=2\nu(1-x^2)\,dW$, where $\nu$ now denotes the effective noise strength fitted in Eq.~\eqref{eq:ensemble_coordinates}.

The second approximation uses the passive rotation for the phase of the transverse readout, $d\varphi=-2\kappa\,dt$. Write $y=R\cos\varphi$, $z=R\sin\varphi$, and $R=\sqrt{1-x^2}$. The feedback in this reduced model changes the transverse radius through $x$. For $R>0$, It\^o's rule gives
\[
 dR=-\frac{x}{R}\,dx-\frac{(dx)^2}{2R^3}
    =-2\nu xR\,dW-2\nu^2R\,dt.
\]
To calculate $dy$ and $dz$, apply the product rule to $y=R\cos\varphi$ and $z=R\sin\varphi$. Since $d\varphi=-2\kappa\,dt$, the terms $dR\,d\varphi$ and $(d\varphi)^2$ vanish in It\^o's rule. The result is
\[
 \begin{aligned}
 dy&=\cos\varphi\,dR-R\sin\varphi\,d\varphi
    =\frac{y}{R}\,dR+2\kappa z\,dt,\\
 dz&=\sin\varphi\,dR+R\cos\varphi\,d\varphi
    =\frac{z}{R}\,dR-2\kappa y\,dt.
 \end{aligned}
\]
Substituting $dR$ gives
\begin{equation}
 \begin{aligned}
 dx&=2\nu(1-x^2)\,dW,\\
 dy&=(2\kappa z-2\nu^2y)\,dt-2\nu xy\,dW,\\
 dz&=(-2\kappa y-2\nu^2z)\,dt-2\nu xz\,dW.
 \end{aligned}
 \label{eq:dx}
\end{equation}
At $x=\pm1$, $y=z=0$ and the coefficients vanish. The It\^o noise terms have zero mean, so ensemble averaging Eq.~\eqref{eq:dx} gives Eq.~\eqref{eq:ensemble_coordinates}, with a constant mean of $x$ and a common transverse decay rate $2\nu^2$.

\end{document}